\documentclass[twocolumn,showpacs,nature,preprintnumbers,amsmath,amssymb]{revtex4-2}

\usepackage{graphicx}
\usepackage{dcolumn}
\usepackage{bm}
\usepackage{color}

\begin{document}

\preprint{ArXiv}

\title{Rediscovering the Art of Science}

\author{$^1$ T.~Ferrus}
\email{taf25@cam.ac.uk}

\affiliation{$^1$ Visiting Researcher, Cavendish Laboratory, J. J. Thomson Avenue, Cambridge CB3 0US, United Kingdom}

\date{\today}

\pacs{01.70.+w,01.75.+m,89.65.-s,89.20.-a,89.65.Ef}

\begin{abstract}

Creativity is fundamental to scientific discovery, yet contemporary research systems often emphasise productivity, competition and measurable outcomes. This essay reflects on the historical relationship between science, philosophy and art, and examines how their progressive separation has influenced scientific culture. While specialisation has enabled extraordinary advances in knowledge and technology, it may also have altered the conditions under which new ideas emerge. Drawing on examples from the history of knowledge, the essay explores the roles of observation, creativity, risk-taking, education and interdisciplinary thinking in the discovery process. It argues that creativity remains essential to scientific progress and that fostering environments that encourage curiosity, intellectual freedom and the exchange of ideas may be as important as evaluating the discoveries that eventually result. Finally, it considers how artificial intelligence invites a renewed reflection on the nature of creativity itself.

\end{abstract}

\maketitle

The San Francisco Declaration on Research Assessment (DORA) of 2012 \cite{DORA} has been a major response by researchers to long-standing concerns regarding the assessment of scientific activity through quantitative metrics such as journal impact factors. Signed by thousands of organisations and researchers worldwide, it reflects a growing dissatisfaction with evaluation systems that often emphasise productivity, competition and measurable outcomes. While DORA has contributed to raising awareness and encouraging changes in assessment practices, it also reveals a broader unease within the scientific community about the direction that modern research has taken.

The concerns expressed through DORA raise a more fundamental question. Are the difficulties currently perceived in academia merely consequences of inadequate assessment methods, funding structures and competitive pressures, or do they reflect a deeper transformation of scientific culture itself? If the latter is true, addressing the symptoms alone may not be sufficient. One must first understand the historical, intellectual and cultural developments that progressively shaped the way science is practised and perceived today.

Science has undoubtedly benefited from increasing professionalisation, specialisation and efficiency. These developments have contributed to extraordinary advances in knowledge and technology. Yet they may also have transformed the conditions under which new ideas emerge. At stake is not only the productivity of science but also its capacity to remain intellectually adventurous, creative and open to unconventional perspectives.

This raises a broader question concerning the relationship between science, philosophy and art. For much of human history, these activities were not viewed as sharply distinct domains but as different expressions of a common desire to understand the world and humanity's place within it. The progressive separation of these forms of inquiry may have generated important benefits, but it may also have altered the ways in which creativity develops and circulates within scientific culture.

To understand how science reached its present form, it is therefore useful to step back and examine how knowledge has been produced, transmitted and organised throughout history. Such a perspective may not only help explain some of the tensions visible in contemporary research, but also allow us to reflect on a more fundamental question: what conditions are necessary for creativity to flourish in science?

Etymologically and historically, \textit{Science} is intrinsically an altruistic body of knowledge, a repository of our understanding of the world surrounding us and of ourselves. Yet science is more than the knowledge accumulated by generations of scholars. It is also the expression of a deeply human desire to understand, explain and question the world in which we live.

Human curiosity has always existed. Long before science became organised into disciplines, institutions or professions, individuals sought explanations for the phenomena surrounding them. They observed the movements of the stars, the changing seasons, the behaviour of living organisms and the forces shaping their environment. The desire to know and to understand appears to be one of humanity's most fundamental characteristics.

Science therefore serves a dual purpose. It contributes to societal progress by improving our ability to understand, predict and sometimes control natural phenomena. At the same time, it allows us to reflect upon ourselves, our origins, our place in the universe and, ultimately, the nature of humanity itself. Many of the greatest scientific questions have not emerged from practical necessity alone but from a profound curiosity about the unknown.

Science is not necessarily about discoveries or achievements but about the path eventually leading to them. It is about methods \cite{Descartes1637}, observation, questioning and progress without the need to necessarily specify its nature or its final purpose. Every answer generates new questions, and every discovery reveals new territories to explore. In this sense, science is not only a body of knowledge but also a continuous human endeavour to expand the boundaries of understanding.

Appreciating those developments requires recalling how the idea of science and scholarship has been shaped throughout history and by many civilisations.

It is worth recalling that in Antiquity knowledge was not divided into the disciplines that we know today. Although distinctions between different forms of knowledge certainly existed, their boundaries were often more fluid than they are now. The same individual could simultaneously be a philosopher, mathematician, astronomer, engineer, artist or statesman. The pursuit of knowledge was viewed less as a collection of specialised professions and more as a broad intellectual endeavour aimed at understanding both nature and humanity.

Human curiosity appears to have been one of the principal driving forces behind this endeavour. Curiosity and observation naturally reinforced one another. The observation of the stars inspired questions about the structure of the heavens. The regularity of the seasons raised questions about time and nature. Geometrical forms, living organisms and social interactions all invited reflection and interpretation. Observation generated questions, and those questions in turn encouraged further observation. In many respects, this dialogue between curiosity and observation remains at the heart of scientific inquiry today.

Ancient Greece has given us a way of thinking and a way to understand nature as well as humanity through figures such as Socrates, Plato, Pythagoras, Euclid and Archimedes \cite{Lloyd1970}. Their work spanned what would today be called mathematics, physics, philosophy, ethics and politics. The objective was not simply to accumulate knowledge but to understand the world as a coherent whole. Yet this spirit was not limited to Greece. Similar approaches could be found in many ancient civilisations. The Assyrian civilisation developed systems of writing, administration and law while preserving knowledge through some of the earliest libraries, including the Library of Ashurbanipal \cite{Robson2008}. The Egyptians combined astronomy, engineering, architecture and artistic expression into a common cultural project. One may cite many more civilisations that contributed to our understanding of the world and whose achievements continue to influence our societies today.

What is particularly striking is that knowledge was still largely viewed as a unified endeavour. Nature served not only as an object of study but also as a source of inspiration. Questions could emerge from philosophy, observation, mathematics, art or practical experience without being confined to rigid disciplinary boundaries. This circulation of ideas across different domains encouraged broad ways of thinking and allowed multiple perspectives to coexist when addressing the same problem.

Although intellectual traditions differed greatly between civilisations, the separation between science, philosophy and art that characterises modern education had not yet fully emerged. The conditions under which knowledge would later be preserved, transmitted and transformed changed profoundly with the arrival of the Middle Ages.

The Middle Ages introduced a major transformation in the way knowledge was perceived and transmitted. The collapse of the Eastern Roman Empire, recurrent wars, famine, epidemics and political instability profoundly affected societies throughout Europe. In such circumstances, people often turned towards religion and spiritual authority in search of explanations and certainty. Intellectual life became increasingly organised around institutions whose primary objective was the preservation, transmission and interpretation of inherited knowledge. While important advances continued to emerge from Europe, Byzantium and the Islamic world, intellectual authority progressively became attached to established doctrines and institutions.

The search for truth through observation, experimentation or independent reasoning did not disappear, but it often had to coexist with systems of thought in which questioning accepted views could become difficult, controversial or sometimes even perceived as a challenge to established authority. Translation, commentary and preservation therefore became dominant scholarly activities. Much of the knowledge inherited from Antiquity survived and evolved through translations, commentaries and scientific developments carried out throughout the Islamic world before progressively returning to Europe.

Yet this period should not be viewed solely as an age of preservation. Important developments continued to occur in philosophy, mathematics, astronomy, architecture and natural philosophy, helping to prepare the intellectual foundations of the Renaissance. Education also remained organised around broad intellectual traditions in which logic, rhetoric, mathematics, music and astronomy were often studied together. Knowledge was still largely viewed as a unified endeavour, and the separation between science, philosophy and art that characterises modern education had not yet fully emerged.

The first universities emerged during this period, including Oxford, Cambridge and Paris \cite{Rashdall1895}. Beyond preserving knowledge, they created environments where scholars from different regions, cultures and educational backgrounds could exchange ideas, confront perspectives and enrich one another's understanding. Such interactions would later play a crucial role in the diffusion and development of knowledge.

Art itself remained deeply connected to intellectual life. Architecture, painting, manuscript illustration and religious art combined aesthetic expression, technical mastery and symbolic representations of the world. The separation between artistic and intellectual activities was still far from complete, even if the conditions for free inquiry and original thought often remained constrained. Over the centuries, however, these institutions, traditions and exchanges gradually prepared the conditions that would eventually give rise to the Renaissance and the Scientific Revolution.

The Renaissance marked a remarkable reunion between artistic creativity and intellectual inquiry. Leonardo da Vinci perfectly embodied this spirit. Painter, engineer, anatomist and inventor, he did not sharply distinguish artistic observation from scientific investigation \cite{Kemp2006}. Understanding nature and representing nature were, in many respects, part of the same endeavour. The Scientific Revolution that followed with Copernicus, Galileo, Kepler and Newton profoundly transformed our understanding of the natural world. Observation, mathematics and experimentation progressively formed a new methodology. Yet these pioneers still operated within a broad intellectual framework where philosophy, natural science and aesthetics remained deeply connected.

Standing against entrenched opinion has always demanded more than technical skill; it has required moral courage and sustained intellectual combat. Creativity may allow new ideas to emerge, but it does not guarantee that they will be understood, accepted or even tolerated. In many cases, the greatest challenge is not to discover something new but to defend that discovery when it conflicts with prevailing beliefs, habits or institutions.

Some ideas challenge the way humanity perceives its place in the world. Galileo endured censure because his observations unsettled the certainties upon which authority had been built \cite{Drake1990}. Darwin's theory of evolution similarly forced a profound reconsideration of humanity's relationship with nature and triggered a prolonged confrontation between empirical evidence and deeply rooted beliefs \cite{DesmondMoore1991}. In both cases, the resistance they encountered arose not only from scientific disagreement but also from the broader implications of their discoveries for society's understanding of itself.

Other ideas challenge the way society functions. Leonardo's inventions and artistic visions projected possibilities that often extended beyond the imagination of his contemporaries \cite{Kemp2006}. Semmelweis paid the price of social exile for insisting that simple hygienic practices could save lives, his vindication arriving only after institutions and individuals were willing to reconsider established habits \cite{Nuland2004}. Their experiences illustrate how new perspectives can encounter resistance whenever they call for changes in behaviour, organisation or accepted practice.

These episodes reveal that creativity and acceptance are not the same thing. A new idea may be insightful, original and even correct while remaining rejected for years or generations. Scientific history therefore reminds us that creativity alone is not sufficient. The individual who proposes a new way of seeing the world must also possess the determination to withstand criticism, misunderstanding and opposition.

Scientific advance is therefore not merely the accumulation of facts but a continuous negotiation between novel perspectives and the cultural frameworks that receive them. Creativity generates new possibilities; courage allows those possibilities to survive long enough to transform our understanding of ourselves and of the world around us.

The separation emerged gradually during the 18$^{\textup{th}}$ and 19$^{\textup{th}}$ centuries. The extraordinary growth of knowledge made it increasingly difficult for a single individual to master several fields simultaneously. Universities organised knowledge into departments, professions and disciplines. Scientific societies appeared, specialised journals were created and research became progressively institutionalised and professionalised.

This transformation brought enormous benefits. Scientific knowledge expanded at an unprecedented pace, leading to remarkable advances in physics, chemistry, medicine and engineering. However, specialisation also produced unintended consequences. The scientist increasingly became a specialist while philosophy and artistic practice evolved along largely independent paths. The Industrial Revolution further accelerated this process. Science acquired a practical and economic function closely linked to technology, production and national competitiveness. Success became increasingly associated with efficiency, productivity and measurable results.

By the 20$^{\textup{th}}$ century the divide had become sufficiently pronounced that C. P. Snow famously described the existence of ``Two Cultures'' \cite{Snow1959}, one scientific and one literary, struggling to communicate effectively with one another. This separation was not merely an educational problem but a cultural obstacle limiting the capacity to address complex societal challenges. We ended up with the philosopher on one side, the artist on the other side, and the scientist somewhere in between. The loss of this transdisciplinary skill is, perhaps, one of the fundamental issues behind the current divide.

Art is nothing else than the ability to project our memories, emotions, ideas and imagination into a representative object. It is the act of transforming something intangible into a form that can be shared, contemplated and experienced by others. The same idea may give rise to a painting, a piece of music, a sculpture, a film or a written work. Creativity lies not only in the idea itself but also in the way it is expressed and represented.

Philosophy is about breaking the fences artificially erected by our education, parental influences and societal choices, and seeing objects and life not for what they are but for what they represent. It is the desire to question what appears obvious and to challenge the assumptions that shape our understanding of the world. It is the ship moving our ideas.

Science is about the deep desire to decipher what nature has given us. It is about observing the world around us, understanding its mechanisms and learning from them. Many of our greatest achievements have originated from recognising solutions that nature had already developed over millions of years. Yet science is not limited to direct observation alone. Some of its most profound advances emerged when observation reached its limits and entirely new concepts had to be imagined in order to explain phenomena that could not be directly seen. Science therefore draws both from the observation of nature and from the creative construction of new ways of understanding it.

Although their purposes may appear different, art, philosophy and science share a common starting point: observation. The artist observes a scene, an emotion or an experience. The philosopher observes human behaviour, ideas and beliefs. The scientist observes nature through experiments, measurements and phenomena. In each case, observation goes beyond simple perception. It is the ability to notice details, relationships and questions that may remain invisible to others.

Observation alone is not sufficient. What follows is interpretation. We compare observations, recognise patterns and attempt to relate them to previous experiences, sometimes from entirely different domains. From this process emerges intuition, the feeling that a hidden connection may exist even before it can be rigorously demonstrated. Not everyone recognises the same patterns, and not everyone draws the same conclusions from them. This is perhaps one of the origins of creativity.

This process is not limited to science. Art and philosophy similarly emerge from the ability to recognise connections and meanings that may remain invisible to others. Is this not one of the foundations of creativity? Some would say that great discoveries are the act of a genius or pure luck. Is it not, on the contrary, due to the scrupulous artistic and inspired mind of an individual, recognising patterns where others see only isolated observations and discovering the details of the world by looking in the `unacceptable' direction?

It is interesting to note that art still talks about scientific discoveries whereas science has mostly abandoned this in the name of productivity. There are several examples of paintings and art exhibitions where the science of discovery is at the core of the work. One of the common, but wrong, views in science is that truth and reality matter more than presentation, but being creative is not simply a question of presentation but mostly a way of thinking, of twisting everything that is apparently preconceived.

Indeed, creativity often starts by looking at the same object, the same observation or the same phenomenon as everyone else, yet seeing something different. The artist discovers a shape, a meaning or an emotion hidden behind an ordinary scene. The scientist discovers an unexpected relationship, an anomaly or a pattern concealed within apparently mundane observations. In both cases, the act of creation originates not from superior knowledge but from a different way of looking at the world.

Perhaps this is why art continues to celebrate scientific discoveries. Astronomy, evolution, genetics or quantum physics have inspired countless works of art because they challenge our perception of reality and invite us to view the world from a new perspective. Curiously, science itself often speaks little about the creative process leading to discovery. Publications generally present a logical and polished narrative where uncertainty, intuition, failed attempts and unexpected observations have largely disappeared. The discovery remains, but the intellectual journey that made it possible is often forgotten.

Yet it is precisely within this journey that creativity resides. To see differently requires the courage to depart from accepted frameworks and to explore ideas that may initially appear unreasonable or unproductive. Such exploration inevitably involves risk. A scientific culture primarily organised around productivity, efficiency and short-term outcomes may therefore struggle to accommodate the very conditions that often lead to original discoveries. Creativity cannot be planned with certainty; it requires freedom, flexibility and occasionally the willingness to venture into directions that appear unacceptable or even irrational at first sight.

Indeed, the conceptual framework within which science is navigating may be too narrow and too restrictive. Creativity rarely emerges without risk \cite{Csikszentmihalyi1996}. To explore a new idea is to venture into uncertain territory where success cannot be guaranteed. Yet this uncertainty is precisely what makes creativity possible. If the outcome is already known, there is little room left for discovery.

Risk and failure are inseparable. Every attempt to challenge an established way of thinking carries the possibility of being wrong. In science, however, failure is often difficult to embrace. While failures are an inevitable part of the discovery process, they may also influence how scientists are perceived by their peers. A failed project, a negative result or an unconventional direction can sometimes be interpreted as poor judgement rather than as a necessary step in intellectual exploration.

The risk is therefore not only scientific but also social and professional. Researchers are constantly subjected to the judgement of colleagues, reviewers and institutions. Career progression, reputation and recognition may all depend on visible success. As a consequence, many scientists may naturally favour questions for which the probability of success appears higher and the potential criticism lower.

A similar mechanism can be observed in funding policies. Funding is often awarded to those who have already demonstrated success and achievement. Such an approach is understandable, as resources are limited and funding agencies seek to maximise the likelihood of positive outcomes. However, past success is not necessarily a measure of future creativity. The most original ideas are often the most uncertain and therefore the most difficult to evaluate. In practice, this may lead to a preference for safe and incremental research over more speculative but potentially transformative directions.

This does not mean that creativity has disappeared from science, nor that risk should be pursued for its own sake. Rather, it suggests that a scientific culture aiming to foster innovation should remain capable of tolerating uncertainty, accepting failure as a natural component of discovery and recognising that originality often emerges from paths whose value cannot be fully assessed in advance. In this sense, flexibility and the willingness to take intellectual risks may be among the most important conditions for creativity to flourish.

What could be done to reconcile art and science? This is not easy as we are educated by a system that often reinforces their separation from an early stage. As a consequence, education itself may have to evolve if creativity is to be cultivated rather than merely expected.

One of the difficulties of modern education is the growing fragmentation of knowledge. Concepts that are deeply connected are frequently taught as independent subjects. In mathematics, geometry, matrices, differential equations and linear algebra are often presented separately, despite describing many of the same underlying structures from different perspectives. The ability to recognise and establish such connections is not merely a technical skill; it is often at the origin of creative thinking.

A similar issue can be found in science education. Students are frequently trained to apply established methods and standard reasoning to solve problems efficiently. While such training is essential, it can sometimes come at the expense of a deeper reflection on the meaning of the concepts being used. Why does a particular model apply? Which assumptions justify its use? Under what conditions might these assumptions fail? Learning to question the foundations of a problem may be just as important as learning to solve it.

Art could play an important role in this process \cite{Johansson2004}. Drawing, painting and other forms of artistic practice should not necessarily disappear from education once scientific specialisation begins. Artistic activities cultivate observation, interpretation and alternative modes of representation. They encourage individuals to look at familiar objects from different perspectives and to explore possibilities that may not be immediately obvious.

Beyond maintaining artistic practice, one could imagine more cross-disciplinary forms of education. Scientific concepts could be translated into drawings, visual compositions or artistic projects. Conversely, artistic creations could become objects of scientific reflection and analysis. The objective would not be to transform scientists into artists or artists into scientists, but to expose both to multiple ways of seeing and thinking about the same problem.

Ultimately, creativity flourishes when ideas can circulate freely between different perspectives. Education therefore has a central role to play, not only in transmitting knowledge but also in creating the conditions under which curiosity, questioning and imagination can develop. Reconnecting science and art may not be about merging disciplines, but about restoring the intellectual dialogue that once existed between them.

There is certainly a counterargument. How can one explain the fantastic scientific development of the 20$^{\textup{th}}$ century if creativity is disregarded? Is this due to the courage of a few scientists or does it mean creativity is not entirely gone?

Creativity is certainly not gone. It may, in fact, be present to some extent in every individual. However, creativity does not emerge automatically. It needs to be cultivated and encouraged. More importantly, it requires an environment in which it can develop and flourish. Such an environment can take many forms. It may arise from education, culture, family influences, personal experiences, the workplace, or simply from being exposed to different ways of thinking.

Creativity also requires the willingness to take intellectual risks. Most new ideas challenge existing assumptions and therefore carry a degree of uncertainty. Not every individual is willing to follow such paths, and not every institution is willing to support them. Yet it is often through these unconventional directions that genuinely new perspectives emerge.

Interdisciplinary interactions can play an essential role in this process. Different disciplines often approach similar questions from entirely different viewpoints. The encounter between these perspectives can reveal possibilities that remain invisible within the boundaries of a single field. In this sense, creativity is not only an individual process but also a collective one, nourished by diversity of thought and experience.

Innovation is both a product of creativity and a source of further creativity. New ideas, new technologies and new discoveries create opportunities for even more creative thinking. In this respect, creativity tends to generate more creativity. A stimulating environment often attracts curious minds and favours the emergence of additional ideas, establishing a positive cycle of intellectual exploration.

The achievements of the 20$^{\textup{th}}$ century therefore do not demonstrate that creativity has become unnecessary. On the contrary, they illustrate how indispensable it remains. The question is perhaps not whether creativity still exists in science, but whether modern scientific culture provides the most favourable conditions for it to flourish. If creativity is a fundamental ingredient of scientific progress, then cultivating the environments that nurture it may be just as important as evaluating the discoveries that eventually emerge from it.

In the 21$^{\textup{st}}$ century, artificial intelligence raises a fascinating question. Current systems are trained using knowledge, data and creations that ultimately originate from human experience. Yet much of the creativity discussed throughout this essay appears deeply rooted in the environments that shape individuals: education, culture, personal experiences, encounters, successes, failures and risk-taking.

Artificial intelligence is already capable of generating text, images, music and even scientific hypotheses that may appear creative. However, one may wonder whether the production of novelty alone is sufficient to define creativity. Throughout history, creativity has often emerged from human curiosity, imagination and the desire to understand or represent the world. It has been nourished by the environments in which individuals evolve and by the unique experiences that shape their perspectives.

Whether a machine can truly become creative therefore depends not only on its ability to generate new combinations of ideas, but perhaps on our understanding of creativity itself. If creativity is inseparable from lived experience, personal history and intellectual risk, can a machine ever become creative in the same sense as a human being? Conversely, if creativity is merely the capacity to produce something novel and meaningful, then perhaps the distinction between human and artificial creation will progressively become less clear.

The answer remains open. More importantly, the question invites us to reflect on what creativity truly is and on why it has played such a central role in art, philosophy and science throughout human history. In this sense, artificial intelligence may not only challenge our technologies but also our understanding of ourselves.


\begin{thebibliography}{99} 

\bibitem{DORA} Declaration on Research Assessment, \textit{San Francisco Declaration on Research Assessment}, 2012. 

\bibitem{Descartes1637} R. Descartes, \textit{Discours de la méthode pour bien conduire sa raison et chercher la vérité dans les sciences}, Jan Maire, Leiden (1637). 

\bibitem{Lloyd1970} G. E. R. Lloyd, \textit{Early Greek Science: Thales to Aristotle}, Chatto and Windus (1970). 

\bibitem{Robson2008} E. Robson, \textit{Mathematics in Ancient Iraq: A Social History}, Princeton University Press (2008). 

\bibitem{Lindberg1992} D. C. Lindberg, \textit{The Beginnings of Western Science}, University of Chicago Press (1992). 

\bibitem{Rashdall1895} H. Rashdall, \textit{The Universities of Europe in the Middle Ages}, Oxford University Press (1895). 

\bibitem{Kemp2006} M. Kemp, \textit{Leonardo da Vinci: The Marvellous Works of Nature and Man}, Oxford University Press (2006). 

\bibitem{Drake1990} S. Drake, \textit{Galileo: Pioneer Scientist}, University of Toronto Press (1990). 

\bibitem{DesmondMoore1991} A. Desmond and J. Moore, \textit{Darwin}, Michael Joseph (1991). 

\bibitem{Nuland2004} S. B. Nuland, \textit{The Doctors' Plague: Germs, Childbed Fever and the Strange Story of Ignaz Semmelweis}, W. W. Norton (2004). 

\bibitem{Snow1959} C. P. Snow, \textit{The Two Cultures and the Scientific Revolution}, Cambridge University Press (1959). 

\bibitem{Koestler1964} A. Koestler, \textit{The Act of Creation}, Macmillan (1964). 

\bibitem{Csikszentmihalyi1996} M. Csikszentmihalyi, \textit{Creativity: Flow and the Psychology of Discovery and Invention}, HarperCollins (1996). 

\bibitem{Johansson2004} F. Johansson, \textit{The Medici Effect}, Harvard Business School Press (2004). 

\bibitem{Bronowski1978} J. Bronowski, \textit{The Origins of Knowledge and Imagination}, Yale University Press (1978). 

\bibitem{Kuhn1962} T. S. Kuhn, \textit{The Structure of Scientific Revolutions}, University of Chicago Press (1962). 

\bibitem{Polanyi1966} M. Polanyi, \textit{The Tacit Dimension}, Doubleday (1966). 

\bibitem{Hadamard1945} J. Hadamard, \textit{The Psychology of Invention in the Mathematical Field}, Princeton University Press (1945). 

\bibitem{Boden2004} M. A. Boden, \textit{The Creative Mind: Myths and Mechanisms}, Routledge (2004). 

\bibitem{Popper1959} K. Popper, \textit{The Logic of Scientific Discovery}, Hutchinson (1959).

\end{thebibliography}
\end{document}